\documentclass[10pt,journal]{IEEEtran}
\usepackage[T1]{fontenc}
\usepackage{amsmath,amssymb,amsthm}
\usepackage{booktabs}
\usepackage{array}
\usepackage{graphicx}
\usepackage{xcolor}
\usepackage{tikz}
\usetikzlibrary{arrows.meta,calc}
\usepackage{cite}
\usepackage{microtype}
\usepackage[hidelinks]{hyperref}
\hypersetup{pdftitle={ORBIT: Exact Symmetry Reduction for Distributed Training Simulation},
pdfauthor={Zhan Song},pdfsubject={Exact symmetry reduction for the simulation of distributed training}}
\makeatletter
\let\orbit@makecaption\@makecaption
\long\def\@makecaption#1#2{%
\ifx\@captype\@IEEEtablestring%
\footnotesize\bgroup\par\centering\@IEEEtabletopskipstrut{\normalfont\footnotesize #1: #2}\par\addvspace{0.5\baselineskip}\egroup%
\@IEEEtablecaptionsepspace
\else
\orbit@makecaption{#1}{#2}%
\fi}
\makeatother

\definecolor{orbitAccent}{HTML}{1F7A3D}
\definecolor{orbitRed}{HTML}{B3261E}
\definecolor{orbitShade}{HTML}{DDDDDD}
\definecolor{orbitGhost}{HTML}{8A8A8A}
\definecolor{orbitRing}{HTML}{B5B5B5}
\definecolor{orbitGrid}{HTML}{DADADA}
\DeclareMathSizes{6.5}{6.5}{5}{5}
\tikzset{orbitfig/.style={x=1pt, y=1pt,
  every node/.style={inner sep=0pt, outer sep=0pt, execute at begin node={\spaceskip 0.25em\relax}}}}

\newtheorem{theorem}{Theorem}
\newtheoremstyle{orbitdef}{2pt}{2pt}{}{\parindent}{\bfseries}{.}{0.5em}{}
\theoremstyle{orbitdef}
\newtheorem{definition}{Definition}
\newcommand{\Rep}{\mathcal R}
\newcommand{\DP}{\mathit{dp}}
\newcommand{\TP}{\mathit{tp}}
\newcommand{\PP}{\mathit{pp}}

\begin{document}
\bstctlcite{IEEEexample:BSTcontrol}
\title{ORBIT: Exact Symmetry Reduction for Distributed Training Simulation}
\author{Zhan Song, Bahar Asgari, Cunxi Yu\\University of Maryland, College Park}
\maketitle

\begin{abstract}
Message-level simulators of distributed training replay one trace per rank,
so their cost grows with the simulated cluster. Most ranks perform the same
operations, but a rank can be omitted only if its messages still arrive at
the right times, which depends on the placement of the ranks. Before the
simulation, ORBIT finds symmetries, permutations of the ranks that
preserve every program and every message delay. Ranks that a symmetry maps
onto each other act at the same times, so ORBIT retains one of them and
computes when the others' messages arrive. A theorem, mechanized in Lean~4
for a formal model of the simulator, states that every retained rank then
sees the same timed events as in the full run, provided that message
delays do not depend on traffic and the simulator treats all ranks alike. In
ASTRA-sim~2.0, extended to break ties within each rank, ORBIT reproduces the full
run's finish times in all 664 comparisons, including 187 in which simulating
one rank per pipeline stage is wrong. Over 468 designs of 4,096 ranks under its default rule, trace
generation and simulation take 92 times less time in total, and the
reduced runs need a median of 72.8 times less memory.
\end{abstract}


\section{Introduction}\label{sec:intro}
Before a training cluster is built, architects simulate it. Simulators such as
ASTRA-sim~2.0~\cite{won2023astrasim2} replay one \emph{trace} per \emph{rank},
the process that drives one accelerator, and compute when every message is
sent and received. A trace records the \emph{program} of its
rank, the sequence of its compute and communication
operations~\cite{sridharan2026mlcommons}, and STAGE~\cite{man2026stage}
generates the traces of a job without running it. Each rank needs its own
trace, so the cost of evaluating a \emph{design}, a choice of network,
parallelization and collective algorithm, grows with the number of ranks.
For a design of 8,192 ranks, trace generation and simulation take more than
six minutes and 1.3\,GB of memory, and a design-space exploration repeats
them for every design.

Most ranks, however, run the same program. The analytical model
Calculon~\cite{isaev2023calculon} therefore describes repeated work once, and
the emulator Maya~\cite{yarlagadda2026maya} executes only representative
processes. A message-level simulator cannot omit ranks as easily. A rank
proceeds when the messages that it waits for have arrived, and the delay of a
message depends on where sender and receiver are placed in the network. Ranks
with the same program thus stay in step on one network and drift apart on
another.

\begin{figure}[t]
\centering
\input{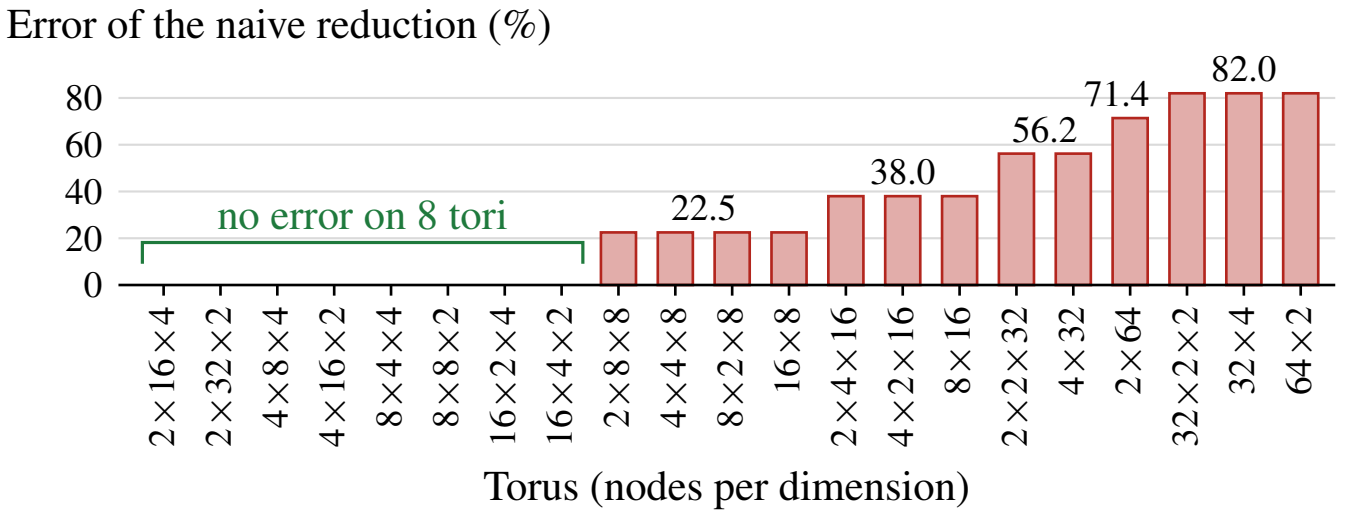}%
\begin{tikzpicture}[orbitfig,
    lbl/.style={font=\fontsize{8}{9}\selectfont},
    num/.style={font=\fontsize{7}{8}\selectfont}]
  \path[use as bounding box] (0,0) rectangle (252,96);
  \def\xo{21}\def\yo{43}\def\ys{0.44}\def\xf{29.5}\def\dx{10.7}

  \foreach \e in {0, 20, 40, 60, 80} {
    \ifnum\e>0 \draw[orbitGrid, line width=0.4pt] (\xo,{\yo+\ys*\e}) -- (250,{\yo+\ys*\e}); \fi
    \node[num, anchor=east] at ({\xo-3},{\yo+\ys*\e}) {\e};
  }
  \node[lbl, anchor=base west] at (0,89.5) {Error of the naive reduction (\%)};

  \foreach \i/\shape/\err/\same in \orbitTorusData {
    \pgfmathsetmacro{\x}{\xf+(\i-1)*\dx}
    \ifnum\same=0
      \path[fill=orbitRed!38, draw=orbitRed, line width=0.5pt] ({\x-3.3},\yo) rectangle ({\x+3.3},{\yo+\ys*\err});
    \fi
    \node[num, rotate=90, anchor=east] at (\x,{\yo-4}) {\shape};
  }
  \draw[line width=0.5pt] (\xo,\yo) -- (250,\yo);
  \foreach \i/\shape/\err/\same in \orbitTorusData
    \draw[line width=0.5pt] ({\xf+(\i-1)*\dx},\yo) -- ++(0,-2);

  \foreach \a/\b/\e in \orbitTorusLabels {
    \ifnum\a=\b \def\orbitNudge{-2.5}\else \def\orbitNudge{0}\fi
    \node[num, anchor=south] at ({\xf+((\a+\b)/2-1)*\dx+\orbitNudge},{\yo+\ys*\e+2.2}) {\e};
  }

  \draw[orbitAccent, line width=0.6pt] ({\xf-4},{\yo+4}) -- ({\xf-4},{\yo+8}) -- ({\xf+7*\dx+4},{\yo+8}) -- ({\xf+7*\dx+4},{\yo+4});
  \node[lbl, text=orbitAccent, anchor=south] at ({\xf+3.5*\dx},{\yo+10.5}) {no error on 8 tori};

  \node[lbl, anchor=base] at ({(\xo+250)/2},2.5) {Torus (nodes per dimension)};
\end{tikzpicture}%
\caption{Error of the naive reduction in the job completion time of 128 ranks
with the ring algorithm on every torus of 128 nodes in two or three
dimensions, under the default rule with links of 960\,GB/s and 936.25\,ns.
ORBIT is exact.}
\label{fig:unchecked}
\end{figure}

Fig.~\ref{fig:unchecked} shows this effect for a job of 128 ranks whose
layers are split into two pipeline stages, simulated on all 21 tori of 128
nodes in two or three dimensions. A torus is a grid of nodes in which every
dimension closes into a ring. A \emph{naive reduction} as in Maya simulates
one rank per stage and assumes that the other ranks of the stage act at the
same times. Its \emph{job completion time}, the time at which the last rank
finishes, is correct on 8 tori and 22.5\% to 82.0\% too long on the other 13.

This letter presents ORBIT,\footnote{Code, experiments and proof: \url{https://github.com/Yu-Maryland/ORBIT}}
which omits ranks only where the result provably
stays exact. Its criterion is a \emph{symmetry}, a permutation of the ranks
that maps the program of every rank onto the program of its image, and every
message onto a message with the same delay. Before the simulation, ORBIT
finds symmetries among a few candidates and retains one rank of each set of
ranks that they map onto each other.

Symmetry reduction is established in model checking, which explores one
representative of each set of equivalent
states~\cite{clarke1996symmetry,emerson1996symmetry}, also in timed
systems~\cite{hendriks2003uppaal}. Symmetries are detected from a static
description~\cite{donaldson2005automatic} or taken from the network
topology~\cite{plotkin2016scaling}. Applied to a trace-driven simulation,
symmetry reduction raises a new problem: a retained rank still waits for
messages from omitted ranks. ORBIT synthesizes the receives of these
messages from the retained rank's timing. Two conditions make this exact:
the symmetry maps programs, collective phases and message delays onto
themselves, and no retained rank exchanges pipeline messages with an omitted
one. We prove exactness under these conditions if message delays do not
depend on traffic, and mechanize the proof in Lean~4~\cite{demoura2021lean4}
for a formal model of the simulator. Implemented for STAGE and ASTRA-sim~2.0,
ORBIT omits ranks in 465 of 468 designs of 4,096 ranks under the default
delay rule of ASTRA-sim, which charges a message for one network dimension,
and in 324 under a sum-of-hops rule, which charges every dimension.

\section{Background and Problem}\label{sec:background}
\begin{figure}[t]
\centering
\def\orbitTz{101}%
\def\orbitHop{14.8}%
\newcommand{\orbitPhase}[5]{%
  \path[#4] ({\orbitTz+\orbitHop*#2+0.4},{#1+3.5}) rectangle ({\orbitTz+\orbitHop*#3-0.4},{#1-3.5});
  \node[font=\fontsize{7}{8}\selectfont] at ({\orbitTz+\orbitHop*(#2+#3)/2},#1) {#5};}%
\newcommand{\orbitMsg}[5]{%
  \draw[#5] ({\orbitTz+\orbitHop*#1},#3) -- ({\orbitTz+\orbitHop*#2},#4);}%
\newcommand{\orbitLanes}[2]{%
  \foreach \k in {0,...,9}
    \draw[orbitGrid, line width=0.3pt] ({\orbitTz+\orbitHop*\k},{#1-10.5}) -- ({\orbitTz+\orbitHop*\k},{#1-50.5});
  \node[lane, anchor=east] at (83.5,{#1-20.5}) {full run};
  \node[lane, anchor=east] at (83.5,{#1-41.8}) {reduced run};
  \node[rkT] at (92,{#1-15}) {3};
  \node[rkT] at (92,{#1-26}) {0};
  \node[goneT] at (92,{#1-37}) {3};
  \node[keptT] at (92,{#1-46.5}) {0};
  \draw[orbitGhost, line width=0.5pt, densely dashed] (\orbitTz,{#1-37}) -- ({\orbitTz+\orbitHop*#2+5},{#1-37});}%
\begin{tikzpicture}[orbitfig,
    ttl/.style={font=\fontsize{8.5}{9.5}\selectfont\bfseries, anchor=base west},
    lbl/.style={font=\fontsize{8}{9}\selectfont},
    lblit/.style={font=\fontsize{8}{9}\selectfont\itshape},
    lane/.style={font=\fontsize{7.5}{8.5}\selectfont\itshape},
    num/.style={font=\fontsize{7}{8}\selectfont},
    rk/.style={circle, draw, fill=white, line width=0.6pt, minimum size=11.6pt,
               font=\fontsize{8}{9}\selectfont},
    kept/.style={rk, draw=orbitAccent, fill=orbitAccent!24, line width=0.8pt},
    gone/.style={rk, draw=orbitGhost, text=orbitGhost, densely dashed},
    rkS/.style={rk, minimum size=9.4pt, font=\fontsize{7}{8}\selectfont},
    rkT/.style={rk, line width=0.5pt, minimum size=8.6pt, font=\fontsize{7}{8}\selectfont},
    keptT/.style={rkT, draw=orbitAccent, fill=orbitAccent!24, line width=0.6pt},
    goneT/.style={rkT, draw=orbitGhost, text=orbitGhost, densely dashed},
    tip/.tip={Stealth[length=3.6pt, width=3.2pt, inset=0.7pt]},
    tipS/.tip={Stealth[length=3pt, width=2.7pt, inset=0.6pt]},
    msg/.style={-tip, line width=0.6pt, shorten <=1pt, shorten >=1pt},
    hop/.style={-tip, line width=0.6pt, shorten <=0.5pt, shorten >=0.5pt},
    syn/.style={-tip, line width=0.8pt, draw=orbitAccent, densely dashed, shorten <=1pt, shorten >=1pt},
    bad/.style={-tip, line width=0.8pt, draw=orbitRed},
    real/.style={-tipS, line width=0.55pt},
    assumed/.style={-tipS, line width=0.7pt, draw=orbitAccent, densely dashed},
    wrong/.style={-tipS, line width=0.7pt, draw=orbitRed, densely dashed},
    fullbar/.style={fill=orbitShade, draw=black!45, line width=0.4pt},
    okbar/.style={fill=orbitAccent!24, draw=orbitAccent, line width=0.5pt},
    badbar/.style={fill=orbitRed!18, draw=orbitRed, line width=0.5pt}]
  \path[use as bounding box] (0,0) rectangle (252,-199);

  \node[ttl] at (0,-8) {(a) Full run};
  \node[lbl, anchor=east] at (31,-40) {stage 0};
  \node[lbl, anchor=east] at (31,-70) {stage 1};
  \node[lane, anchor=east] at (31,-51.5) {pipeline};
  \node[lane, anchor=east] at (31,-59.5) {messages};
  \node[lblit] at (72.5,-21.5) {one all-reduce phase};
  \foreach \i/\x in {0/41, 1/62, 2/83, 3/104} {
    \pgfmathtruncatemacro{\j}{\i+4}
    \node[rk] (a\i) at (\x,-40) {\i};
    \node[rk] (a\j) at (\x,-70) {\j};
    \draw[msg] (a\i) -- (a\j);
  }
  \foreach \i/\j in {0/1, 1/2, 2/3, 4/5, 5/6, 6/7} \draw[msg] (a\i) -- (a\j);
  \draw[msg] (a3) to[out=150, in=30] (a0);
  \draw[msg] (a7) to[out=-150, in=-30] (a4);

  \node[ttl] at (131,-8) {(b) Reduced run};
  \node[lbl, anchor=east] at (163,-40) {sends at $t$};
  \node[lbl, text=orbitAccent] at (203,-21.5) {synthesized at $t+D$};
  \node[lane, text=orbitAccent, anchor=east] at (163,-55.5) {retained};
  \node[lane, text=orbitGhost] at (213.5,-55.5) {omitted};
  \node[kept] (b0) at (171.5,-40) {0};
  \node[kept] (b4) at (171.5,-70) {4};
  \foreach \i/\x in {1/192.5, 2/213.5, 3/234.5} {
    \pgfmathtruncatemacro{\j}{\i+4}
    \node[gone] (b\i) at (\x,-40) {\i};
    \node[gone] (b\j) at (\x,-70) {\j};
  }
  \draw[msg] (b0) -- (b1);
  \draw[msg] (b4) -- (b5);
  \draw[msg] (b0) -- (b4);
  \draw[syn] (b3) to[out=150, in=30] (b0);
  \draw[syn] (b7) to[out=-150, in=-30] (b4);

  \node[ttl] at (0,-93.5) {(c) Stage on a ring of four nodes: exact};
  \begin{scope}[shift={(21,-116.5)}]
    \draw[orbitRing, line width=0.6pt] (0,0) circle (15.5);
    \foreach \a in {90, 0, -90}
      \draw[msg] (\a-19:15.5) arc[start angle=\a-19, end angle=\a-71, radius=15.5];
    \draw[msg, draw=orbitAccent, line width=0.9pt] (161:15.5) arc[start angle=161, end angle=109, radius=15.5];
    \foreach \k/\a in {0/90, 1/0, 2/-90, 3/180} \node[rkS] at (\a:15.5) {\k};
    \node[font=\fontsize{7.5}{8.5}\selectfont, text=orbitAccent] at (0,0) {$D{=}1$};
  \end{scope}
  \orbitLanes{-86}{3}
  \foreach \k in {0,1,2} {
    \pgfmathtruncatemacro{\n}{\k+1}
    \orbitPhase{-101}{\k}{\n}{fullbar}{\n}
    \orbitPhase{-112}{\k}{\n}{fullbar}{\n}
    \orbitPhase{-132.5}{\k}{\n}{okbar}{\n}
    \orbitMsg{\k}{\n}{-104.7}{-108.3}{real}
    \orbitMsg{\k}{\n}{-123}{-128.8}{assumed}
    \fill[orbitAccent] ({\orbitTz+\orbitHop*\k},-123) circle (1.4);
  }
  \node[num, anchor=base west] at ({\orbitTz+\orbitHop*4.3},-110) {rank 3 sends at 0, 1, 2,};
  \node[num, anchor=base west, text=orbitAccent] at ({\orbitTz+\orbitHop*4.3},-119) {as the reduced run assumes};

  \node[ttl] at (0,-144.5) {(d) Stage on four adjacent nodes of a ring of eight: wrong};
  \begin{scope}[shift={(21,-170)}]
    \draw[orbitRing, line width=0.6pt] (0,0) circle (18.5);
    \foreach \a in {-90, -135, 180, 135} \fill[orbitRing] (\a:18.5) circle (2);
    \foreach \a in {90, 45, 0}
      \draw[hop] (\a-15.5:18.5) arc[start angle=\a-15.5, end angle=\a-29.5, radius=18.5];
    \foreach \k/\a in {0/90, 1/45, 2/0, 3/-45} \node[rkS] (d\k) at (\a:18.5) {\k};
    \draw[bad, shorten >=0.5pt] (-45:12) arc[start angle=-45, end angle=60, radius=12] to[out=150, in=-80] (d0);
    \node[font=\fontsize{7.5}{8.5}\selectfont, text=orbitRed] at (-5.8,-0.5) {$D{=}3$};
  \end{scope}
  \orbitLanes{-137}{9}
  \foreach \k in {0,1,2} {
    \pgfmathtruncatemacro{\n}{\k+1}
    \pgfmathtruncatemacro{\arr}{\k+3}
    \orbitPhase{-152}{\k}{\n}{fullbar}{\n}
    \orbitMsg{\k}{\arr}{-155.7}{-159.3}{real}
  }
  \orbitPhase{-163}{0}{3}{fullbar}{1}
  \orbitPhase{-163}{3}{4}{fullbar}{2}
  \orbitPhase{-163}{4}{5}{fullbar}{3}
  \orbitPhase{-183.5}{0}{3}{okbar}{1}
  \orbitPhase{-183.5}{3}{6}{badbar}{2}
  \orbitPhase{-183.5}{6}{9}{badbar}{3}
  \orbitMsg{0}{3}{-174}{-179.8}{assumed}
  \orbitMsg{3}{6}{-174}{-179.8}{wrong}
  \orbitMsg{6}{9}{-174}{-179.8}{wrong}
  \fill[orbitAccent] (\orbitTz,-174) circle (1.4);
  \foreach \k in {3,6} \fill[orbitRed] ({\orbitTz+\orbitHop*\k},-174) circle (1.4);
  \node[num, anchor=base west] at ({\orbitTz+\orbitHop*5.4},-154.5) {rank 3 sends at 0, 1, 2,};
  \node[num, anchor=base west, text=orbitRed] at ({\orbitTz+\orbitHop*5.4},-163.5) {not 0, 3, 6 as assumed};

  \draw[line width=0.5pt] (\orbitTz,-189) -- ({\orbitTz+\orbitHop*9+5},-189);
  \foreach \k in {0,...,9} {
    \draw[line width=0.5pt] ({\orbitTz+\orbitHop*\k},-189) -- ++(0,-2);
    \node[num] at ({\orbitTz+\orbitHop*\k},-195.2) {\k};
  }
  \node[lane, anchor=east] at ({\orbitTz-5},-195.2) {time (hops)};
\end{tikzpicture}%
\caption{The running example, two pipeline stages of four ranks. (a) One
all-reduce phase per stage, and the pipeline messages. (b) The reduced run
retains ranks 0 and~4. (c),~(d) The first three phases on two placements of a
stage, with time in hops. A bar is a phase of a rank, an arrow a message from
rank~3 to rank~0, and a dot a send of rank~3 that the reduced run assumes.}
\label{fig:mechanism}
\end{figure}
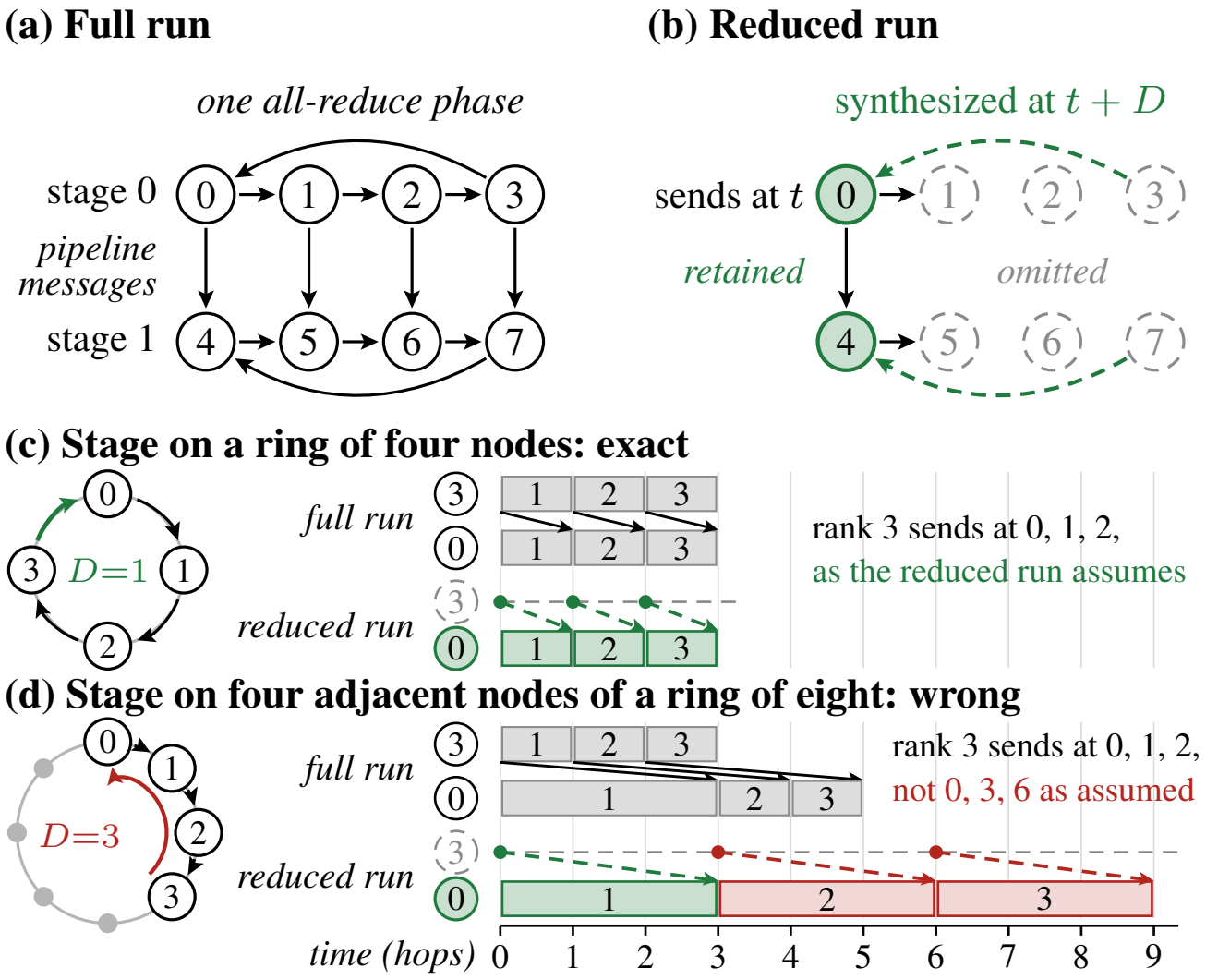
Data parallelism splits each batch of a training job across ranks, tensor
parallelism splits the weights of each layer, and pipeline parallelism splits
the layers into consecutive \emph{stages}.
Their degrees, written $\DP$, $\TP$ and $\PP$, multiply: with $\DP=16$,
$\TP=4$ and $\PP=2$, the job of Fig.~\ref{fig:unchecked} has 128 ranks. A rank is identified by its stage $p\in P$ and
by one index $x_k\in X_k$ for each other kind of parallelism $k\in K$, which
we call a \emph{coordinate}, so the set of ranks is
$\mathcal V=P\times\prod_{k\in K}X_k$.

Each rank $r$ executes its program $\mathcal T_r$, which contains two kinds
of communication. The first is a \emph{collective} such as all-reduce, which
combines a tensor from every rank of a \emph{communicator} and returns the
result to all of them. The communicators of coordinate $k$ are the sets of
ranks that differ only in $x_k$. The simulator executes a collective in
\emph{phases}. In each phase, a rank \emph{issues} its sends and \emph{posts}
a receive for every message addressed to it, and it starts its next phase as
soon as these receives have completed, without waiting for the other ranks.
The \emph{collective algorithm} determines who sends to whom in each phase.
In the ring algorithm of Fig.~\ref{fig:mechanism}(a), every rank sends to its
successor. In the direct algorithm, every rank sends to every other rank in
one phase, and in the halving-doubling algorithm to one partner whose index
differs from its own in one bit. The second kind of communication is a
\emph{pipeline message}, by which a rank passes its output to a rank of the
next stage with one send and one receive outside any collective.

A \emph{placement} assigns every rank its own node of the network, so a job of $N$ ranks runs on $N$ nodes. In our jobs, rank~$r$ runs
on node~$r$, with ranks numbered from the data-parallel index fastest to the
stage slowest, and node~$r$ at $(r\bmod n_0,\lfloor r/n_0\rfloor\bmod n_1,\dots)$ on dimensions of $n_0,n_1,\dots$ nodes. For a message of $b$ bytes from $u$ to $v$, the simulator derives two delays from their nodes: the message arrives $D(u,v,b)$ after it is sent, and the send
completes at $u$ after $C(u,v,b)$. ORBIT requires that neither delay
depends on other traffic, which holds for the congestion-unaware analytical backend of ASTRA-sim~2.0 but not for its congestion-aware backends.

A \emph{run} gives every rank $r$ an \emph{event stream}
$\mathcal E(r)$, the sequence of its operations with their start and
completion times, and a \emph{finish time} $F(r)$ at which its last operation completes. The job completion time is $\max_r F(r)$. The \emph{full run} simulates all ranks, and a
\emph{reduced run} \emph{omits} all but the \emph{retained} ranks $\Rep\subseteq\mathcal V$.

\begin{definition}[Exactness]\label{def:exact}
A reduced run is \emph{exact} if
\begin{equation}
\mathcal E_{\Rep}(r)=\mathcal E_{\rm full}(r)\quad\text{for every } r\in\Rep,
\label{eq:projection}
\end{equation}
that is, if no retained rank can tell the two runs apart.
\end{definition}

The problem is to find a small $\Rep$, and a way to simulate it without the
omitted ranks, for which the reduced run is exact.

\section{Exact Symmetry Reduction}\label{sec:method}
Fig.~\ref{fig:mechanism}(a) shows a job with two stages of four ranks. Each
stage is one communicator and runs an all-reduce with the ring algorithm, and
every rank of stage~0 then sends a pipeline message to one rank of stage~1.
The reduced run of Fig.~\ref{fig:mechanism}(b) retains ranks 0 and~4. In every phase,
rank~0 posts a receive for a message from rank~3, which is omitted. The
reduced run \emph{synthesizes} this receive: it lets the receive complete at
$t+D$, where $t$ is the time at which rank~0 issues its own send of the phase
and $D$ is the delay from rank~3 to rank~0. This is the time of the full run
only if rank~3 also issues its send at~$t$.

Whether it does depends on the placement. Let every link take
one unit of time, a hop. In
Fig.~\ref{fig:mechanism}(c), a stage occupies a ring of four
nodes. Every message takes one hop, so all ranks start every phase together,
and the reduced run is exact. In
Fig.~\ref{fig:mechanism}(d), the stage occupies four adjacent nodes of a
ring of eight. The message from rank~3 to rank~0 now takes three hops,
and every other message one. Rank~3 waits
one hop and issues its second send at time~1, whereas rank~0 waits three hops
and issues its second send at time~3. The second message of rank~3 thus
arrives at time~4, but the reduced run synthesizes its receive at $3+3=6$,
and rank~0 completes the first three of its six phases at time~9 instead
of~5 in the full run.

A pipeline message cannot be synthesized in this way, because its receiver
does nothing at the time of the send from which that time could be read. ORBIT
therefore retains both ends of every pipeline message, here ranks 0 and~4.

\emph{Symmetries and the check.} A synthesized receive is thus correct if
the simulator cannot tell the omitted sender from the retained receiver, that
is, if renaming the ranks changes nothing that it computes. A program lists
each execution of a collective, called an \emph{invocation}, as one operation
without its messages. We therefore describe every invocation $c$ by its
\emph{phase graph} $H_c$, with an arc $e$ from $u$ to $v$ for every message,
labeled $\lambda(e)$ with what the simulator needs to execute it, such as its
phase and size. A permutation $g$ of the ranks renames every rank $u$ in a
program, a phase graph or a label to $g(u)$, and $g(c)$ is the invocation
that $c$ becomes.

\begin{definition}[Symmetry]\label{def:symmetry}
A permutation $g$ of the ranks that preserves their initial states is a
global rank \emph{symmetry} if
\begin{equation}
\begin{gathered}
\mathcal T_{g(r)}=g\mathcal T_r,\quad g(H_c)=H_{g(c)},\quad \lambda(g e)=g\lambda(e),\\
(D,C)(g u,g v,b_e)=(D,C)(u,v,b_e)
\end{gathered}
\label{eq:automorphism}
\end{equation}
for all ranks $r$, invocations $c$ and messages $e$ of size $b_e$ from $u$ to
$v$, pipeline messages included. Here $\mathcal T_r$ is the program of
rank~$r$, $H_c$ the phase graph of invocation~$c$, $\lambda(e)$ the label of
message~$e$, and $D$ and $C$ its arrival and send-completion.
\end{definition}

Only the delays depend on the placement. Rotating both stages by one position is a symmetry
in Fig.~\ref{fig:mechanism}(c) but not in Fig.~\ref{fig:mechanism}(d), where
the message from rank~2 to rank~3 takes one hop and its image, from rank~3
to rank~0, takes three hops.

ORBIT's \emph{check} tests only a few \emph{candidates} that the collective
algorithms suggest, one coordinate at a time. A candidate for coordinate $k$
changes only the index $x_k$ of every rank. It is the rotation $x_k\mapsto x_k+1 \bmod |X_k|$ for the ring and the
direct algorithm, and each flip of one bit, $x_k\mapsto x_k\oplus 2^j$, for
the halving-doubling algorithm. The candidates that satisfy
Eq.~\eqref{eq:automorphism} generate a group $G_k$, the set of all their
compositions. If $G_k$ is transitive on every communicator of coordinate $k$,
that is, if it maps every index to every other one, ORBIT \emph{certifies}
$k$ and retains the indices $Y_k=\{0\}$, and otherwise $Y_k=X_k$, so that
\begin{equation}
\Rep=P\times\prod_{k\in K}Y_k,\qquad
|\Rep|=|P|\prod_{k:Y_k=X_k}|X_k|.
\label{eq:count}
\end{equation}

On the 16$\times$8 torus of Fig.~\ref{fig:unchecked}, a data-parallel
communicator occupies a ring of 16 nodes, and a tensor-parallel
communicator four adjacent nodes of a ring of eight, as in
Fig.~\ref{fig:mechanism}(d). ORBIT certifies only data parallelism and
retains $2\cdot4=8$ ranks. Over all 21 tori, it retains 2 ranks on 8 tori,
8 on 10 and 32 on 3.

Composing the symmetries of the certified coordinates maps every omitted rank
onto a retained one. The ranks that these symmetries map onto each other form
an \emph{orbit}, and $\Rep$ holds one rank of each orbit. An omitted sender
of a collective and the retained rank that waits for it differ only in a
certified coordinate, so a symmetry also maps the one onto the other.

Pipeline messages are never synthesized, so for the set $\mathcal A$ of
their sender--receiver pairs, the check verifies that
\begin{equation}
(u,v)\in\mathcal A\ \land\ (u\in\Rep\lor v\in\Rep)
\quad\Longrightarrow\quad \{u,v\}\subseteq\Rep.
\label{eq:closure}
\end{equation}
Jobs generated by STAGE pass it, as the two ends of a pipeline message
differ only in their stage and Eq.~\eqref{eq:count} retains all stages.

\emph{The reduced run and its exactness.} Let $t_{c,\phi}(r)$ be the
time at which a retained rank $r$ issues its sends and posts its receives in
phase $\phi$ of invocation $c$. Its receive of a message $e$ from an omitted
sender $u$ is synthesized to complete at
\begin{equation}
t_{\rm syn}(e)=t_{c,\phi}(r)+D(u,r,b_e),
\label{eq:synthesis}
\end{equation}
the $t+D$ of the example. A send to an omitted rank completes after $C$ as in
the full run, and its message is discarded.

\begin{table}[t]
\caption{Assumptions of Theorem~\ref{thm:projection}.}
\label{tab:premises}
\centering\footnotesize
\setlength{\tabcolsep}{4pt}\renewcommand{\arraystretch}{1.05}
\begin{tabular}{@{}>{\raggedright\arraybackslash}p{0.88\columnwidth}>{\raggedleft\arraybackslash}p{\dimexpr0.12\columnwidth-8pt\relax}@{}}
\toprule
Assumption, ensured by the simulator (S) or the check (\checkmark) & \\
\midrule
\emph{A1 (receive completion)}: receives affect later scheduling only through completion time and recorded metadata. & S\\
\addlinespace[2pt]
\emph{A2 (sender symmetry)}: for each retained rank $r$ and omitted collective sender $u$ of $r$, some global rank symmetry maps $u$ onto $r$. & \checkmark\\
\addlinespace[2pt]
\emph{A3 (equivariance)}: rank-local transition and scheduling\newline rules, including tie-breaking and message matching,\newline commute with every global rank symmetry. & S\\
\addlinespace[2pt]
\emph{A4 (phase alignment)}: each collective phase issues its sends and posts its receives together, and matched collective sends and receives occupy the same position in their respective programs. & S, \checkmark\\
\addlinespace[2pt]
\emph{A5 (closure)}: $\Rep$ satisfies Eq.~\eqref{eq:closure}. & \checkmark\\
\addlinespace[2pt]
\emph{A6 (isolation)}: omitted ranks affect retained scheduling and resource state only through message arrivals and send completions, with delays $D$ and $C$ independent of traffic and receiver state. & S\\
\bottomrule
\end{tabular}
\end{table}

Eq.~\eqref{eq:synthesis} is correct only if $u$ issues its send at
$t_{c,\phi}(r)$ in the full run, which the assumptions of
Table~\ref{tab:premises} ensure. A1, A3 and A6 describe the simulator: a rank
reacts to a receive only through its completion time, the same rules apply
to every rank, and ranks interact only through messages with fixed delays.

\begin{theorem}[Exactness of the reduction]\label{thm:projection}
Let a deterministic discrete-event simulator with fixed rank-local
programs and no deadlock in the full run simulate the retained ranks $\Rep$
with the receive synthesis of Eq.~\eqref{eq:synthesis}. Under A1--A6,
Eq.~\eqref{eq:projection} holds.
\end{theorem}
\noindent\emph{Proof sketch.} By determinism, Eq.~\eqref{eq:automorphism}
and A3, every symmetry maps the full run onto itself. By A2 and A4, whose
equal positions make the symmetry map $c$ onto itself, an omitted sender $u$
therefore issues its send at the instant $t_{c,\phi}(r)$
at which the retained receiver $r$ posts its receive, so
Eq.~\eqref{eq:synthesis} gives the time of the full run. An induction over
the events in causal order extends this to every event of $\Rep$, since A1
and A6 exclude any other influence of the omitted ranks and A5 keeps both
ends of every pipeline message.\hfill$\square$

For the retained set of Eq.~\eqref{eq:count}, a symmetry maps every omitted
rank onto a retained one, so the two finish at the same time, and both runs
report the same set of finish times,
\begin{equation}
\{F_{\rm full}(r):r\in\mathcal V\}
=\{F_{\Rep}(r):r\in\Rep\}.
\label{eq:finish}
\end{equation}

We mechanized this argument in Lean~4 for a formal
model with the programs, phases and delays of
Section~\ref{sec:background}. Lean checks Theorem~\ref{thm:projection},
Eq.~\eqref{eq:finish}, and that the retained set of Eq.~\eqref{eq:count}
satisfies A2. The assumptions that the check establishes are hypotheses of
the formal theorem, and the others hold in the formal model by construction.
The formal model has no event queue and no scheduling inside a rank, so the
proof does not cover simulator code. Our repository contains the
proof and argues from the source of ASTRA-sim that it meets the assumptions
marked S.

\section{Implementation and Evaluation}\label{sec:evaluation}
\emph{Implementation.} For a job generated by STAGE, we let STAGE synthesize
only the traces of the retained ranks, which are all that the reduced run
needs, and the check reads one trace
per stage and derives the rest with STAGE's own rules. We
extend ASTRA-sim~2.0 with the receive synthesis of Eq.~\eqref{eq:synthesis} and a
rank-local order of simultaneous events. Stock ASTRA-sim~2.0 runs them as
scheduled, which depends on the rank numbers, so ranks that a symmetry maps
onto each other can break a tie differently, which A3 excludes. Our order changes no finish time, and with
the reduction off, every finish time matches stock ASTRA-sim~2.0 in all runs
we compared.

\emph{Setup.} All jobs come from STAGE and run on the congestion-unaware
analytical backend of ASTRA-sim~2.0. Its \emph{default rule} charges a
message only for the first dimension in which the nodes of sender and
receiver differ, even if they differ in several. Our \emph{sum-of-hops rule}
routes it through each such dimension in turn and charges every hop its link
latency and the transfer once, as ASTRA-sim~2.0 does within one dimension.
Both rules ignore other traffic and thus satisfy A6.

\emph{Exactness.} ORBIT is exact in all 664 comparisons under the
default rule, with both runs on our extension of ASTRA-sim~2.0. They span
tori, switches and the multi-dimensional networks of the ASTRA-sim~2.0
paper~\cite{won2023astrasim2}, all three algorithms and 32 to 32,768 ranks, of which ORBIT
retains 1 to 4,096. Every retained rank finishes at the same time in
both runs, and both runs report the same set of finish times. The
comparisons under the sum-of-hops rule are exact too. We also logged every
event of reduced runs under the default rule and of one under the
sum-of-hops rule, and each retained rank has the same event stream as in the full run. In
187 out of 664 comparisons, ORBIT retains
more than one rank per stage, and the naive reduction is wrong in every one,
by up to 6,722\% in the job completion time on a 2048$\times$2 torus whose
data-parallel ring closes with a link of 1,023 hops into the retained rank.

Both A2 and A5 are needed. On the 32$\times$2 torus with $\DP=16$,
reflecting the data-parallel index, $x_k\mapsto15-x_k$, keeps every delay,
unlike the rotation of Fig.~\ref{fig:mechanism}(d), but reverses the ring.
It thus violates Eq.~\eqref{eq:automorphism} and A2, and treated as a
symmetry, it changes the event streams of all 16 retained ranks. On a switch
of 32 nodes, retaining rank~0 but omitting its pipeline peer
violates A5 and makes rank~0 finish 50.2\% too early.

\begin{table}[t]
\caption{Mean wall-clock time and peak memory of three repetitions of the workflow on an AMD EPYC 9334 server, each within 12.1\% of the mean.}
\label{tab:cost}
\centering\footnotesize
\setlength{\tabcolsep}{4.6pt}\renewcommand{\arraystretch}{1.05}
\begin{tabular}{@{}rrrrrrr@{}}
\toprule
  & & \multicolumn{2}{c}{Time (s)} & & \multicolumn{2}{c}{Memory (MB)}\\
\cmidrule(lr){3-4}\cmidrule(l){6-7}
Ranks & Retained & Full run & ORBIT & Speedup & Full run & ORBIT\\
\midrule
\multicolumn{7}{@{}l}{\emph{Default rule, check on templates}}\\
8,192 & 2 & 379.55 & 4.59 & 83$\times$ & 1,286 & 137\\
\addlinespace[2pt]
\multicolumn{7}{@{}l}{\emph{Sum-of-hops rule, check on all traces}}\\
4,096 & 256 & 109.78 & 32.31 & 3.40$\times$ & 4,078 & 1,007\\
1,024 & 1,024 & 15.41 & 17.29 & 0.89$\times$ & 385 & 385\\
\bottomrule
\end{tabular}
\end{table}

\emph{Cost.} Table~\ref{tab:cost} measures trace generation, check and
simulation for a four-layer transformer of $N$ ranks with $\TP=16$, $\PP=2$,
$\DP=N/32$ and the ring algorithm, on a ring of 16 nodes, a fully connected
dimension of 8 and a switch of $N/128$. At 8,192 ranks under the default
rule, ORBIT retains one rank per stage, as at 512 to 4,096 ranks with the
data- or the tensor-parallel index fastest. The simulation drops
from 351\,s to 0.03\,s, trace generation from 25.8\,s to 4.3\,s, the
check costs 0.06\,s, and staging and start-up take the rest. Reading one trace
per stage works only under the default rule, so under the sum-of-hops rule
the check reads all traces, and with 256 of 4,096 ranks retained, the
workflow still runs 3.40 times faster.

\begin{figure}[t]
\centering
\input{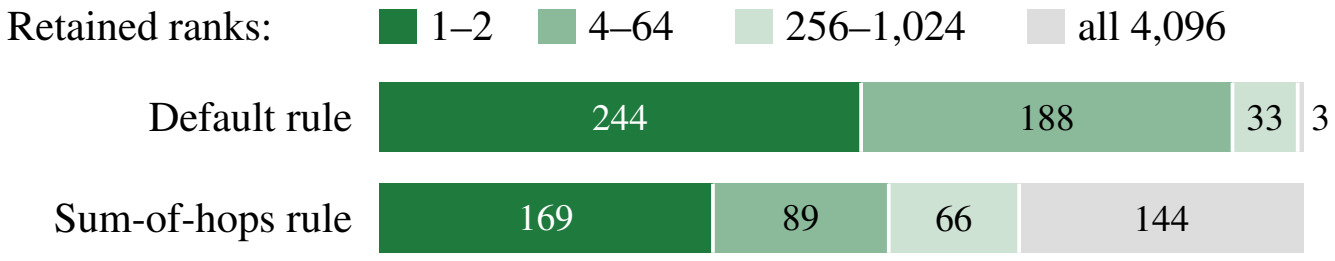}%
\newcommand{\orbitBar}[3]{%
  \node[lbl, anchor=base east] at ({\xo-5},{#3+3.9}) {#1};
  \foreach \a/\b/\n/\k in #2 {
    \edef\orbitFill{\orbitBinFill{\k}}\edef\orbitText{\orbitBinText{\k}}
    \fill[fill=\orbitFill] ({\xo+\xs*\a},#3) rectangle ({\xo+\xs*\b},{#3+13});
    \ifnum\n>20
      \node[num, text=\orbitText] at ({\xo+\xs*(\a+\b)/2},{#3+6.5}) {\n};
    \else
      \node[num, anchor=west] at ({\xo+\xs*\b+1.5},{#3+6.5}) {\n};
    \fi
  }
  \foreach \a/\b/\n/\k in #2 {
    \ifnum\a>0 \draw[white, line width=0.7pt] ({\xo+\xs*\a},#3) -- ({\xo+\xs*\a},{#3+13}); \fi
  }}%
\begin{tikzpicture}[orbitfig,
    lbl/.style={font=\fontsize{8}{9}\selectfont},
    num/.style={font=\fontsize{7}{8}\selectfont}]
  \path[use as bounding box] (0,0) rectangle (252,48);
  \def\xo{70}\def\xs{0.3718}
  \def\orbitBinFill#1{\ifcase#1 orbitAccent\or orbitAccent!52\or orbitAccent!22\or orbitShade\fi}
  \def\orbitBinText#1{\ifcase#1 white\or black\or black\or black\fi}

  \node[lbl, anchor=base west] at (0,40) {Retained ranks:};
  \foreach \x/\k/\t in {70/0/{1--2}, 100/1/{4--64}, 137/2/{256--1{,}024}, 192/3/{all 4{,}096}} {
    \edef\orbitFill{\orbitBinFill{\k}}
    \fill[fill=\orbitFill] (\x,39.4) rectangle ++(7,6.4);
    \node[lbl, anchor=base west] at ({\x+9.5},40) {\t};
  }

  \orbitBar{Default rule}{\orbitBinsLowest}{19}
  \orbitBar{Sum-of-hops rule}{\orbitBinsSumhops}{0}
\end{tikzpicture}%
\caption{The 468 designs of 4,096 ranks by the number of retained ranks.}
\label{fig:applicability}
\end{figure}

\emph{Applicability.} Fig.~\ref{fig:applicability} sorts 468 designs of
4,096 ranks by the number of retained ranks. They combine 26 networks (all 11
tori of two dimensions and the 10 of three with at least 8 nodes per
dimension, four combinations of a ring with a fully connected dimension, and a
switch), nine parallelizations with \mbox{$\TP\in\{4,8,16\}$} and
\mbox{$\PP\in\{1,2,4\}$}, and the ring or the halving-doubling algorithm.
Under the default rule, every halving-doubling design retains one rank per
stage, and the median design with the ring algorithm 8 ranks. The workflow, with the check on templates, takes 92 times less time
in total than with full runs, and a median of 256 times less per design
without trace generation. In the 465 reduced designs, the simulation
needs a median of 72.8 times less memory. Under the sum-of-hops rule,
ORBIT omits ranks in all 234 halving-doubling designs and in 90 of the
234 designs with the ring algorithm.

\emph{Design decisions.} A design space exploration needs the right winner. Among 56
designs of 32,768 ranks, which combine 14 networks with the ring algorithm and
the four parallelizations with the largest median error of the naive reduction at
4,096 ranks, the full run and ORBIT both pick the 32$\times$32$\times$32
torus with $\TP=16$ and $\PP=2$, at 76.2\,ms. The naive reduction
overestimates it by 34\% and selects the 64$\times$32$\times$16 torus with
$\TP=16$ and \mbox{$\PP=4$}, at 100.1\,ms, 31\% longer.

\emph{Congestion.} Congestion, which A6 excludes, makes the delay of a
message depend on other traffic. ASTRA-sim~2.0 models it in the
congestion-aware version of its analytical backend, in which every link sends
one message at a time and queues the others. On this backend, which supports
networks of one dimension, we compared reduced and full runs of 157 designs
of 16 to 4,096 ranks. The reduced run is exact in all 19 on fully connected
networks, but a retained rank's finish time is wrong in 15 of the 80 on
switches, by up to 12.5\%, and in all 58 on rings, by up to 76.1\%.

\section{Conclusion}
ORBIT omits ranks only where symmetries guarantee an exact reduced run, with
a proof mechanized for a formal model of the simulator. Next, we will add
link queues to the model to cover congestion, for symmetries that map links
onto links.

\bibliographystyle{IEEEtran}
\bibliography{ref}

@IEEEtranBSTCTL{IEEEexample:BSTcontrol,
  CTLuse_forced_etal       = "yes",
  CTLmax_names_forced_etal = "6",
  CTLnames_show_etal       = "1"
}

@inproceedings{won2023astrasim2,
  author    = {William Won and Taekyung Heo and Saeed Rashidi and Srinivas Sridharan and Sudarshan Srinivasan and Tushar Krishna},
  title     = {{ASTRA-sim2.0}: Modeling Hierarchical Networks and Disaggregated Systems for Large-model Training at Scale},
  booktitle = {Proc. IEEE Int. Symp. Perform. Anal. Syst. Softw. (ISPASS)},
  pages     = {283--294},
  year      = {2023}
}

@inproceedings{sridharan2026mlcommons,
  author    = {Srinivas Sridharan and Andy Balogh and Bradford M. Beckmann and Brian Coutinho and Louis Feng and Sheng Fu and Sanshan Gao and Mehryar Garakani and Taekyung Heo and David Kanter and others},
  title     = {{MLCommons Chakra}: Advancing Performance Benchmarking and Co-design using Standardized Execution Traces},
  booktitle = {Proc. MLSys},
  volume    = {8},
  pages     = {451--468},
  year      = {2026}
}

@inproceedings{man2026stage,
  author    = {Changhai Man and Joongun Park and Hanjiang Wu and Huan Xu and Srinivas Sridharan and Tushar Krishna},
  title     = {Scalable Synthesis of Distributed {LLM} Workloads through Symbolic Tensor Graphs},
  booktitle = {Proc. ISCA},
  pages     = {2425--2441},
  year      = {2026},
  doi       = {10.1109/ISCA66397.2026.00170}
}

@inproceedings{yarlagadda2026maya,
  author    = {Srihas Yarlagadda and Amey Agrawal and Elton Pinto and Hakesh Darapaneni and Mitali Meratwal and Shivam Mittal and Pranavi Bajjuri and Srinivas Sridharan and Alexey Tumanov},
  title     = {Maya: Optimizing Deep Learning Training Workloads using {GPU} Runtime Emulation},
  booktitle = {Proc. EuroSys},
  pages     = {1738--1758},
  year      = {2026},
  doi       = {10.1145/3767295.3769366}
}

@inproceedings{demoura2021lean4,
  author    = {Leonardo de Moura and Sebastian Ullrich},
  title     = {The {Lean 4} Theorem Prover and Programming Language},
  booktitle = {Proc. CADE},
  pages     = {625--635},
  year      = {2021},
  doi       = {10.1007/978-3-030-79876-5_37}
}

@article{clarke1996symmetry,
  author  = {Edmund M. Clarke and Reinhard Enders and Thomas Filkorn and Somesh Jha},
  title   = {Exploiting Symmetry in Temporal Logic Model Checking},
  journal = {Formal Methods in System Design},
  volume  = {9},
  number  = {1--2},
  pages   = {77--104},
  year    = {1996}
}

@inproceedings{donaldson2005automatic,
  author    = {Alastair F. Donaldson and Alice Miller},
  title     = {Automatic Symmetry Detection for Model Checking Using Computational Group Theory},
  booktitle = {Proc. Int. Symp. Formal Methods (FM)},
  pages     = {481--496},
  year      = {2005}
}

@inproceedings{hendriks2003uppaal,
  series = {LNCS},
  volume = {2791},
  author    = {Martijn Hendriks and Gerd Behrmann and Kim G. Larsen and Peter Niebert and Frits W. Vaandrager},
  title     = {Adding Symmetry Reduction to {Uppaal}},
  booktitle = {Proc. Int. Workshop Formal Modeling and Analysis of Timed Systems (FORMATS)},
  pages     = {46--59},
  year      = {2003},
  doi       = {10.1007/978-3-540-40903-8_5}
}

@inproceedings{isaev2023calculon,
  author    = {Mikhail Isaev and Nic McDonald and Larry Dennison and Richard Vuduc},
  title     = {Calculon: A Methodology and Tool for High-Level Co-Design of Systems and Large Language Models},
  booktitle = {Proc. SC},
  year      = {2023},
  doi       = {10.1145/3581784.3607102}
}

@article{emerson1996symmetry,
  author  = {E. Allen Emerson and A. Prasad Sistla},
  title   = {Symmetry and Model Checking},
  journal = {Form. Methods Syst. Des.},
  volume  = {9},
  number  = {1--2},
  pages   = {105--131},
  year    = {1996},
  doi     = {10.1007/BF00625970}
}

@inproceedings{plotkin2016scaling,
  author    = {Gordon D. Plotkin and Nikolaj Bj{\o}rner and Nuno P. Lopes and Andrey Rybalchenko and George Varghese},
  title     = {Scaling Network Verification Using Symmetry and Surgery},
  booktitle = {Proc. ACM Symp. Principles Program. Lang. (POPL)},
  pages     = {69--83},
  year      = {2016},
  doi       = {10.1145/2837614.2837657}
}
\end{document}